\documentclass[aip,jcp,amsmath,amssymb,reprint]{revtex4-2}
\usepackage[T1]{fontenc}\usepackage{lmodern}\usepackage{graphicx}\usepackage{dcolumn}\usepackage{bm}\usepackage[version=3]{mhchem}
\usepackage{xcolor}\usepackage[hidelinks]{hyperref}
\providecommand{\AQ}[1]{}

\newcommand{\K}{\ensuremath{\,\mathrm{K}}}
\newcommand{\mNm}{\ensuremath{\,\mathrm{mN\,m^{-1}}}}

\newcommand{\TwHept}{286}           
\newcommand{\TwOct}{413}            
\newcommand{\uTwHept}{4}    
\newcommand{\uTwOct}{3}
\newcommand{\DTw}{127}              
\newcommand{\TloHept}{225}          
\newcommand{\ThiHept}{345}
\newcommand{\TloOct}{225}
\newcommand{\ThiOct}{440}

\begin{document}

\preprint{AIP/123-QED}

\title{Sensitivity of \texorpdfstring{\textit{n}}{n}-alkane wetting temperatures on water to interfacial tensions}

\author{Fawaz Hrahsheh}
\email[Author to whom correspondence should be addressed: ]{fhrahsheh@hct.ac.ae}
\affiliation{Higher Colleges of Technology, ETS, MZWC, Abu Dhabi, 58855, United Arab Emirates}

\author{Moaz M. Altarawneh}
\affiliation{Department of Physics, American University of Sharjah, P.O. Box 26666, Sharjah, United Arab Emirates}

\author{Gerald Wilemski}
\email{wilemski@mst.edu}
\affiliation{Department of Physics, Missouri University of Science and Technology, Rolla, Missouri 65409, USA}

\date{\today}

\begin{abstract}
The wetting temperature $T_w$, at which an oil starts to spread on water instead of forming lenses, is set by the balance of three interfacial tensions. To determine how sensitive $T_w$ is to these tensions, we calculated the liquid--vapor and liquid--liquid tensions of \textit{n}-heptane and \textit{n}-octane on water over \TloHept--\ThiHept\K\ and \TloOct--\ThiOct\K, respectively, by molecular dynamics with the TraPPE-UA and TIP4P/2005 models, and from them the initial spreading coefficients and contact angles of the pure liquids. Near the transition, the initial spreading coefficient changes by only 0.017--0.020\mNm\ per kelvin, so that $T_w$ moves by about 50--60\K\ per mN\,m$^{-1}$ of change in the tensions. As a result, one methylene unit, which raises the alkane-side tensions by only about 2\mNm, mainly through the alkane surface tension, shifts the initial wetting temperature by about \DTw\K, from ${\approx}\TwHept$\K\ for heptane to ${\approx}\TwOct$\K\ for octane (68\% statistical interval 123--134\K). By contrast, interfacial water does not distinguish between the alkanes. Its tetrahedral and disordered populations and hydrogen-bond and reorientation times respond to replacing vapor by an alkane but hardly change with chain length and single out neither wetting temperature. Below about 300\K, the contact angle of octane levels off at ${\approx}29^\circ$, whereas that of heptane keeps increasing down to about 240\K. Thus, absolute wetting temperatures require tensions accurate to a few tenths of a mN\,m$^{-1}$, whereas differences between related oils are much less sensitive to errors in the model.
\end{abstract}

\maketitle

\section{Introduction}
	
	Whether an organic liquid spreads over water or remains as discrete lenses matters in atmospheric aerosol formation and aging, crude-oil recovery, natural-gas processing and oil-spill remediation. For a lens of oil (here an \textit{n}-alkane, a) on water (w) in contact with vapor, the outcome is determined by three interfacial tensions through the spreading coefficient\cite{Rowlinson2002}
	\begin{equation}
		S = \gamma_w - (\gamma_a + \gamma_{aw}),
		\label{eqn1}
	\end{equation}
	where $\gamma_w$ and $\gamma_a$ are the water/vapor and alkane/vapor surface tensions, respectively, and $\gamma_{aw}$ is the water/alkane interfacial tension. When $S<0$, the oil wets water only partially, with a finite contact angle $\theta_c$ given by\cite{Rowlinson2002}
	\begin{equation}
		\cos\theta_c=\frac{\gamma_{w}^2-\gamma_{aw}^2-\gamma_{a}^2}{2\gamma_{aw}\gamma_{a}}.
		\label{eqn2}
	\end{equation}
	Equation~\eqref{eqn2} has a solution only if the three tensions satisfy the triangle inequalities, which reduce to $S\leq0$ because $\gamma_w$ is the largest of the three, and we set $\theta_c=0$ for $S\geq0$. Complete wetting occurs when $S=0$ and $\theta_c=0$, at the wetting temperature $T_w$. We use ``wetting temperature'' rather than ``critical wetting temperature'' because the latter implies a continuous transition, whereas wetting transitions of alkanes on water can be first order.\cite{Ragil1996,Bertrand2000} Only initial (non-mutually-saturated) spreading coefficients and contact angles are computed here,\cite{Neupane2021} so that $T_w$ denotes the initial wetting temperature, at which the initial spreading coefficient changes sign. In the text, we omit the word ``initial'' except where the distinction matters (Sec.~\ref{sec:wetting}). The route from partial to complete wetting of alkanes on water can pass through intermediate regimes,\cite{Ragil1998,Bonn2001,Weiss2007,Ash2012} but we are concerned here only with the final transition.
	
	Evaluating Eqs.~\eqref{eqn1} and \eqref{eqn2} from experiment is less straightforward than it appears. As Gibbs noted,\cite{Gibbs1961} the relevant tensions are those of the mutually saturated liquids, and these are rarely reported, although the adsorption of short alkanes on water and its effect on $\gamma_w$ have been studied.\cite{Hauxwell1970,Jho1978,Matsubara1988,Hauxwell1992} Alkane--water interfacial tensions are themselves scarce and inconsistent. Several studies report values at a single temperature,\cite{Goebel1997,Mitrinovic2000,Donahue1952,Rehfeld1967} and the temperature-dependent data\cite{Matsubara1988,Aveyard1965,Mori1984,Zeppieri2001} lie systematically below the most careful single-temperature measurements,\cite{Goebel1997,Mitrinovic2000} probably because of trace surface-active impurities. Reliable experimental tensions over a wide temperature range are therefore not available.\cite{Neupane2021}
	
	Simulations face similar difficulties. Computed surface tensions are plentiful for pure liquids, in particular for water\cite{Vega2007,Sakamaki2011,Neupane2021,Hrahsheh2024} and, to a lesser extent, for \textit{n}-alkanes up to decane,\cite{Ismail2007,Ibergay2007,Mendoza2008,Amat2010,Braun2013,Hernandez2013,Galicia2017,Underwood2018,Neupane2021} but only a few studies treat mixtures.\cite{Biscay2011,Naeiji2019} Simulations of water/alkane interfacial tensions\cite{VanBuuren1993,Zhang1995,Rivera2003,Patel2003,Jang2004,Nicolas2004,Xiao2010,Kunieda2012,Zhang2012,Neyt2014,Ghadar2014,Qiu2017,Rucker2020,Neupane2021,Hrahsheh2023} are mostly limited to one state point or a narrow temperature range. The results also depend on the force field and on the details of the protocol (system size, cutoff, time step, run length), so the wetting behavior cannot be assembled from published simulation data. All three tensions must be computed consistently.
	
	Experiments on alkanes on water\cite{Ragil1996,Bertrand2000,Takii1993,Akatsuka1995} and on brine\cite{Shahidzadeh1998,Rafai2004} show the expected trend. The spreading coefficient increases (becomes less negative) with temperature,\cite{Takii1993,Akatsuka1995} and $\theta_c$ decreases toward $T_w$,\cite{Rafai2004} in agreement with theory for water\cite{Weiss2001,Weiss2004,Weiss2007b,Boinovich2007,Boinovich2009} and brine.\cite{Weiss2004,Weiss2007b} Simulations, however, have revealed anomalies at low temperature. Nonane/water nanodroplets showed a contact angle that increased with temperature below 300\K,\cite{Hrahsheh2013} and Neupane and Wilemski\cite{Neupane2021} found that, while octane and nonane on water wet classically at high temperature, the contact angle of octane on water modeled with the extended simple point charge (SPC/E) potential decreases on cooling. They linked this behavior to secondary inflection points in the temperature dependence of both the water/vapor and water/octane tensions.
	
	Chain length also matters at a fixed temperature. At 295\K, simulations with a water--alkane interaction tuned to experiment place heptane at, or just above, the onset of complete wetting ($S\approx+0.27$\mNm), but they give clear partial wetting for octane ($S\approx-2$\mNm).\cite{Hrahsheh2023} By contrast, octane on TIP4P/2005 water reaches complete wetting only near 420\K.\cite{Neupane2021} Heptane and octane differ by a single methylene unit, and at 295\K\ they lie on opposite sides of the transition. They therefore provide a direct test of how much one methylene unit can shift $T_w$, and why.
	
	Here we calculate $\gamma_w$, $\gamma_a$ and $\gamma_{aw}$ for heptane and octane on water over wide temperature ranges, and we obtain $S(T)$, $\theta_c(T)$ and $T_w$ for both systems. We then ask whether the ${\sim}\DTw$\K\ difference comes from a chain-length-dependent change in the hydrogen-bond structure or dynamics of interfacial water or from the alkane-side tensions themselves. Apart from the simulations of octane and nonane on water by Neupane and Wilemski,\cite{Neupane2021} we are unaware of any earlier simulation of how the wetting temperature of alkanes on water depends on chain length.
	
	\section{Models and methods}\label{sec:methods}
	
	\subsection{Force fields}\label{sec:ff}
	
	We described the \textit{n}-alkanes with the united-atom version of the Transferable Potentials for Phase Equilibria force field (TraPPE-UA),\cite{Martin1998,Keasler2012,Maerzke2009,Zhang2005} which is widely used for phase equilibria, interfacial properties and phase transitions of alkanes.\cite{Modak2013,Bourque2017,Bourque2016,Yi2009,Yi2011,Hrahsheh2013,Yamamoto2016,Obeidat2015,Hrahsheh2017,Hrahsheh2023} Bond lengths were constrained, while bond-angle bending and dihedral torsion were described by the standard TraPPE potentials. Water was described by the rigid four-site TIP4P/2005 model,\cite{Abascal2005} whose surface tension has been validated by several methods.\cite{Vega2007,Alejandre2010,Miguez2010,Sakamaki2011}
	
	We took the water--alkane Lennard-Jones interaction from our earlier work.\cite{Hrahsheh2023} The O--C well depth follows a modified Lorentz--Berthelot rule,\cite{Lorentz1881,Berthelot1898} $\epsilon_{OC}=(1+r)\sqrt{\epsilon_O\epsilon_C}$, where $\epsilon_O$ and $\epsilon_C$ are the O--O and C--C well depths, respectively. In that work, we mapped the dependence of $S$ and $\theta_c$ on $r$ for heptane at 295\K\ and selected $r=0.12$ because it brings the simulated initial spreading coefficient close to the experimental value, $S_\mathrm{exp}=0.57$\mNm, obtained from the data of Goebel and Lunkenheimer.\cite{Goebel1997} Their careful measurements of the alkane surface tensions and water/alkane interfacial tensions were made only at 295\K, so that $r$ could be calibrated only at this temperature. The resulting well depths are $\epsilon_{OC}=0.890$ and 0.610\,kJ\,mol$^{-1}$ for CH$_3$ and CH$_2$ groups, respectively. They differ because the TraPPE-UA well depth of CH$_3$ is about twice that of CH$_2$, whereas $r$ is the same for both. Using this single value of $r$, the simulated water/alkane interfacial tensions, spreading coefficients and contact angles of \textit{n}-pentane to \textit{n}-hexadecane at 295\K\ agree with experiment, including the change from complete to partial initial wetting between heptane and octane.\cite{Hrahsheh2023} The parametrization is thus validated across chain length rather than for heptane alone. We use the same $r$ here for both alkanes at all temperatures. Since this value was fixed at 295\K, the temperature dependence of $S$, and hence $T_w$ and $\theta_c(T)$, are predictions of the model. This assumes that the water--alkane dispersion interaction does not depend on temperature, as the other Lennard-Jones parameters of both force fields do not. Because the same $r$ reproduces the chain-length dependence at 295\K, we expect it to describe the difference between heptane and octane at other temperatures as well, but the absolute wetting temperatures far from 295\K, in particular $T_w$ of octane near 413\K, rest on this assumption. We did not vary $r$ here, so that its effect on $T_w$ and $\Delta T_w$ remains untested.
	
	\subsection{Simulation protocol}\label{sec:protocol}
	
	Simulations were carried out with GROMACS 2024.4.\cite{Vanderspoel2005,Hess2008,Pall2020,Abraham2015} The equations of motion were integrated with the leap-frog algorithm using a 2\,fs time step, as in the simulations of TIP4P/2005 water by Yuan \textit{et al.},\cite{Yuan2026} with periodic boundary conditions in all three directions. The temperature was controlled with the v-rescale thermostat\cite{Bussi2007} (time constant 0.2\,ps for the three-phase systems and 0.5\,ps for the pure liquids). The water molecules were kept rigid with the SETTLE algorithm,\cite{Miyamoto1992} and the alkane bonds were constrained with the LINCS algorithm.\cite{Hess1997} Electrostatic interactions were treated with particle-mesh Ewald (PME),\cite{Darden1993} and Lennard-Jones dispersion with its LJ-PME variant,\cite{Essmann1995,Wennberg2013} both with a 1.5\,nm real-space cutoff. LJ-PME removes the truncation error that otherwise biases the computed surface tensions and liquid densities.\cite{Intveld2007,Fischer2015,Toutouni2021}

	In all simulations, the reciprocal-space part of LJ-PME used the geometric combination rule of GROMACS, while the real-space Lennard-Jones interactions used the TraPPE-UA and TIP4P/2005 parameters with the modified O--C well depth. To determine the value of $r$, we used the same settings and thermostat as in our previous work,\cite{Hrahsheh2023} but with a 2\,fs time step instead of 5\,fs. We find the same value, $r=0.12$, as obtained with the 5\,fs time step, which means that the calibration does not depend on the time step. Since $r$ is determined with these settings, the geometric-rule approximation beyond the cutoff is part of the calibrated model. The Lorentz--Berthelot rule can be used in the reciprocal-space part only with additional direct-space corrections,\cite{Wennberg2015} and we did not test how the choice of rule affects the temperature dependence of the tensions. In addition, at 295\K, the water/heptane three-phase tension obtained here with 2\,fs, $68.93\pm0.13$\mNm, agrees with the 5\,fs value of 69.10\mNm,\cite{Hrahsheh2023} and the alkane-side tensions agree within 0.17\mNm\ (Sec.~S1 in the supplementary material).

	Table~\ref{table.sys} lists the simulated systems. Each three-phase system of the wetting analysis consisted of a water slab sandwiched between two alkane slabs, each of which faced vapor, so that the box contains two water/alkane and two alkane/vapor interfaces. Both systems contain approximately the same number of alkane united atoms, ${\approx}2400$, so that the two production boxes have the same geometry. Their lateral size, $3.5\times3.5$\,nm, is that of the boxes in which $r$ was calibrated.\cite{Hrahsheh2023} The box gives isotropic bulk regions in both liquids and a vapor gap wide enough to decouple the two alkane/vapor interfaces across the periodic boundary. At 395--420 and 440\K, we extended the octane runs to 200\,ns to reduce the uncertainty of $S$ near its zero crossing. The run at 425\K\ is a 100\,ns repetition of a run in which the octane had separated from one water face (Sec.~S6 in the supplementary material).

	\begin{table*}[t]
	\centering
	\small
	\caption{Simulated systems. $N_w$ and $N_a$ are the numbers of water and alkane molecules, $t_\mathrm{eq}$ and $t_\mathrm{prod}$ the equilibration and production times of each run. All boxes are periodic slabs with a vapor gap along $z$.}
	\label{table.sys}
	\begin{ruledtabular}
		\begin{tabular}{lcclcc}
			System & $N_w$ & $N_a$ & Box/nm$^3$ & Temperatures & $t_\mathrm{eq}$, $t_\mathrm{prod}$/ns \\
			\hline
			\multicolumn{6}{l}{\textit{Wetting analysis (tensions; the three-phase runs also give the temperature-resolved structure)}} \\
			Water/heptane & 1500 & 343 & $3.5\times3.5\times25$ & 225--345\,K, 25 runs$^{a}$ & 10, 200 \\
			Water/octane & 1500 & 300 & $3.5\times3.5\times25$ & 225--440\,K, 44 runs & 10, 100$^{b}$ \\
			Water/vapor & 2048 & & $\approx 4.0\times4.0\times20$ & 280--440\,K, 27 runs$^{c}$ & 1 or 10,$^{d}$ 200$^{e}$ \\
			Heptane/vapor & & 350 & $\approx 4.0\times4.0\times20$ & 225--345\,K, 29 runs$^{f}$ & 1, 200 \\
			Octane/vapor & & 308 & $4.0\times4.0\times20$ & 225--440\,K, 44 runs & 10, 100 \\
				\hline
			\multicolumn{6}{l}{\textit{Structural analysis (water/vapor reference, chain-length comparison and cross-check)}} \\
			Water/vapor & 2048 & & $\approx4.0\times4.0\times20$ & 225--345\,K, 29 runs & 1, 200$^{g}$ \\
			Water/heptane$^{h}$ & 2048 & $2\times175$ & $4.0\times4.0\times30$ & 225--345\,K, 29 runs & 1, 100 \\
			Water/octane$^{h}$ & 2048 & $2\times154$ & $4.0\times4.0\times30$ & 225--440\,K, 48 runs$^{i}$ & 1, 100 \\
			Water/\textit{n}-alkane, C$_6$--C$_{14}$$^{j}$ & 2048 & $2\times N$$^{j}$ & $4.0\times4.0\times30$ & 295\,K & 1, 100$^{k}$ \\
			
		\end{tabular}
	\end{ruledtabular}
	\begin{minipage}{\textwidth}\footnotesize\vspace{3pt}
		$^a$ Steps of 5\K, plus 282, 283 and 284\K\ as replica sets. $^b$ 200\,ns at 395--420 and 440\K. $^c$ 280, 283, 290--340\K\ in steps of 10\K\ and 350--440\K\ in steps of 5\K; the other water/vapor tensions are taken from Ref.~\onlinecite{Hrahsheh2024}. $^d$ 1\,ns below 350\K, 10\,ns otherwise. $^e$ 100\,ns at 350--390\K. $^f$ Steps of 5\K, plus 277, 279, 281 and 283\K. $^g$ Only the first 100\,ns were analyzed, except at 295\K\ (200\,ns). $^h$ Temperature scan used as a cross-check of the production runs (Sec.~S13 in the supplementary material); for octane, only 225--410\K\ was analyzed (Sec.~S6 in the supplementary material). $^i$ Steps of 5\K, plus 427, 429, 431 and 433\K. $^j$ \textit{n}-Hexane, \textit{n}-heptane, \textit{n}-octane, \textit{n}-decane, \textit{n}-dodecane and \textit{n}-tetradecane, with $N=205$, 175, 154, 123, 103 and 88 molecules in each of the two alkane slabs. For the hydrogen-bond dynamics, \textit{n}-pentane, \textit{n}-nonane, \textit{n}-undecane, \textit{n}-tridecane, \textit{n}-pentadecane and \textit{n}-hexadecane were added in boxes of the same kind. $^k$ 85\,ns for \textit{n}-tetradecane, and 84--95\,ns for four of the added alkanes (Sec.~S14 in the supplementary material).
	\end{minipage}
\end{table*}

	We added three water/heptane state points near the wetting temperature of heptane, 282, 283 and 284\K, as 20 independent replicas of 10\,ns each. The replicas were started from configurations taken every 10\,ns from the 285\K\ run with new velocities and equilibrated for 2\,ns at the new temperature, so that these three points share their starting frames with the 285\K\ run. At 225 and 240\K, where the supercooled water fluctuates slowly, 20 such replicas were added to the 200\,ns water/heptane run and to the 100\,ns water/octane run, started from frames of the run at the same temperature, and the results of run and replicas were combined (Sec.~\ref{sec:tensions}).
	
	The pure liquids were simulated in separate slab boxes (Table~\ref{table.sys}), in which the slabs are 5.3--5.5\,nm thick for the alkanes and about 3.9\,nm for water. For the water/vapor tension, we combined two sets of values for TIP4P/2005 water (Table~S3 in the supplementary material). At 18 temperatures between 225 and 345\K\ (225--275\K\ in steps of 5\K\ and 285--345\K\ in steps of 10\K), we took the tensions and their standard errors from our earlier work,\cite{Hrahsheh2024} which used the same time step of 2\,fs and cutoff of 1.5\,nm, and 20 configurations at each temperature, each with a production time of 300\,ns. The tensions at the 27 further temperatures of Table~\ref{table.sys} were simulated in this work.
	
	All simulations were carried out in the canonical (NVT) ensemble. Since each box contains a vapor gap, every liquid slab coexists with its own saturated vapor rather than with a gas at atmospheric pressure. The octane runs above the normal boiling point of octane (398.8\K,\cite{Beckmuller2022} that is, the runs at 400--440\K) therefore lie on the liquid--vapor coexistence curve of the model, and they describe stable liquids at their saturation pressure rather than superheated ones. All tensions above the normal boiling points, and hence $T_w$ of octane, thus refer to the liquids in coexistence with their own vapor, at pressures that remain modest. Experimentally, the saturation pressure of octane is about 1.5\,bar at 413\K\ and 2.8\,bar at 440\K, from the Antoine equation of Willingham \textit{et al.}\cite{Willingham1945} extrapolated slightly beyond its range, and 440\K\ lies at 0.77 of the critical temperature of octane, 569\K,\cite{Beckmuller2022} well away from the critical region.
	
	To verify that each water/octane run contains two water/octane interfaces, we calculated the number of octane sites within 2\,nm outside each face of the water slab in the runs at 405--440\K\ (Sec.~S6 in the supplementary material). At 430 and 435\K, the octane separated from one water face during production (after 40.5 and 91.5\,ns, respectively) and did not return. We excluded these two runs from all analyses. Such separations are not unexpected in boxes of this size. Exposing one water face costs a free energy $SA$, where $A$ is the face area, and at 425--435\K\ the initial spreading coefficient gives only $SA\approx0.5$--$0.9\,k_\mathrm{B}T$ ($k_\mathrm{B}T/A\approx0.48$\mNm). Adsorption of octane vapor on the bare face lowers its tension below $\gamma_w$ and reduces this cost further. At 405--425 and 440\K, both faces remained covered.
	
	Below about 250\K, TIP4P/2005 water is supercooled, and octane is near its freezing point at the lowest temperatures studied. We observed no crystallization in any run. The density profiles remained liquid-like (Sec.~\ref{sec:profiles}), and all tensions vary smoothly with temperature (Sec.~\ref{sec:tensions_res}).
	
	\subsection{Two-state analysis of interfacial water}\label{sec:twostate}
	
	We analyzed the structure of interfacial water in two sets of runs (Table~\ref{table.sys}). For the temperature dependence, we used the three-phase production runs of the wetting analysis themselves, at 225--345\K\ for heptane and at 225--440\K\ for octane without the runs at 430 and 435\K, so that the structure and the tensions come from the same systems. These runs stored a configuration every 100\,ps. The water/vapor reference (225--345\K) and the chain-length comparison at 295\K\ (\textit{n}-hexane to \textit{n}-tetradecane) used separate boxes of 2048 water molecules, about $4\times4$\,nm wide, to match the interface area used by Yuan \textit{et al.}\cite{Yuan2026} in their simulations of the TIP4P/2005 water/vapor interface. In the alkane systems, the water slab is sandwiched between two alkane slabs. These runs used the same force fields and interaction treatment, a thermostat time constant of 0.5\,ps, and stored a configuration every 1\,ps. In all runs, the first 5\,ns were discarded.
	
	Water/heptane and water/octane boxes of the same kind, simulated between 225 and 345 or 410\K, serve as a cross-check of the temperature scan (Sec.~S13 in the supplementary material). Their thinner alkane films (2.6\,nm, against 3.4\,nm in the production boxes) lower the three-phase tensions by 0.24--0.36\mNm\ (Sec.~S7 in the supplementary material), and we discuss this effect with the other systematic uncertainties in Sec.~\ref{sec:wetting}.
	
\begin{figure*}[tb]
		\centering
		\includegraphics[width=\textwidth]{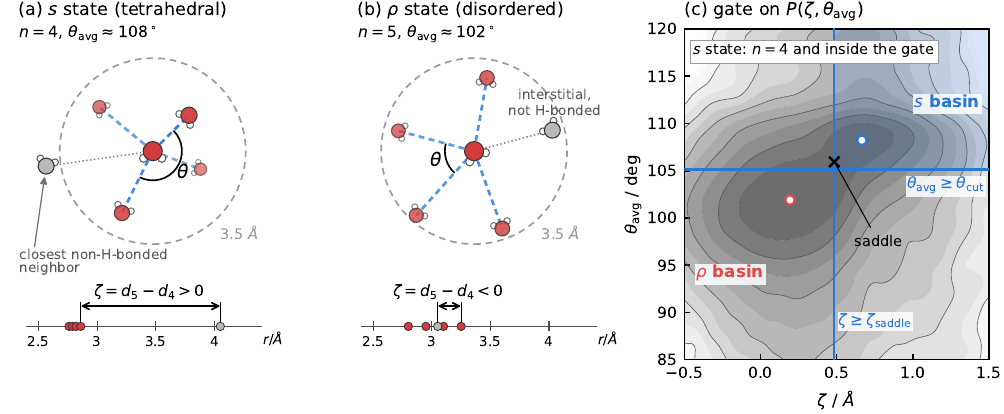}
		\caption{Basin criterion for $s$-state water. (a) An $s$-state molecule has exactly four hydrogen-bonded neighbors within 3.5\,\AA\ in a near-tetrahedral arrangement and a gap to its closest non-hydrogen-bonded neighbor, $\zeta=d_5-d_4>0$. (b) In a $\rho$-state molecule, a non-hydrogen-bonded neighbor enters the first shell, the O--O--O angles are distorted and $\zeta\leq0$. (c) $P(\zeta,\theta_\mathrm{avg})$ of water/heptane at 295\K\ for molecules 12--22\,\AA\ from the slab center, with the $s$- and $\rho$-state maxima (circles) and the saddle (cross). A molecule is counted as $s$-state if it has four neighbors and lies inside the gate (shaded), $\zeta\geq\zeta_\mathrm{saddle}$ and $\theta_\mathrm{avg}\geq\theta_\mathrm{cut}$. Distances and angles in (a) and (b) are schematic.}
		\label{fig:basin}
	\end{figure*}

	We analyzed the structure of interfacial water within the two-state picture of liquid water,\cite{Tanaka1998,Tanaka2000,Russo2014,Shi2018} in which each molecule belongs either to a locally favored, tetrahedral $s$ state or to a disordered, denser $\rho$ state (Fig.~\ref{fig:basin}a,b). Each molecule is characterized by two descriptors. The first, $\zeta$, is the difference between the distances to its closest non-hydrogen-bonded neighbor and its farthest hydrogen-bonded neighbor.\cite{Russo2014} The second, $\theta_\mathrm{avg}$, is the average O--O--O angle formed with its nearest neighbors.\cite{Muthachikavil2022,Muthachikavil2024} Hydrogen bonds were identified with the geometric criterion of Luzar and Chandler,\cite{Luzar1996} $r(\mathrm{O\cdots O})\le3.5$\,\AA\ and $\angle(\mathrm{H{-}D\cdots A})\le30^\circ$. Neighbors were counted within 3.5\,\AA, which is the first minimum of the oxygen--oxygen radial distribution function $g_\mathrm{OO}(r)$, and the neighbors defining $\zeta$ were sought within 6\,\AA, well beyond the gap to the second shell. We excluded the molecules for which $\zeta$ is undefined, because they have no hydrogen-bonded or no non-hydrogen-bonded neighbor inside this window, rather than assigning them $\zeta=0$, since this value would place them spuriously at the $\rho$-state peak. In the density profiles, these molecules count as $\rho$-state water, because they cannot pass the $\zeta$ condition, and only molecules with fewer than two neighbors, for which $\theta_\mathrm{avg}$ is undefined, are left out (at most 1.5\% of all molecules, at 440\K). At each temperature, the joint distribution $P(\zeta,\theta_\mathrm{avg})$\cite{Yu2023,Yuan2026} was built from 100 configurations spaced evenly over each run after the first 5\,ns. This distribution shows separate $s$- and $\rho$-state peaks joined through a saddle point.
	
	We counted a molecule as $s$-state only if it lies in the $s$ basin of $P(\zeta,\theta_\mathrm{avg})$ (Fig.~\ref{fig:basin}c), that is, if it has exactly four neighbors within 3.5\,\AA, if its $\theta_\mathrm{avg}$ exceeds the four-neighbor cutoff of Muthachikavil \textit{et al.}\cite{Muthachikavil2024} (the angle at which the $\theta_\mathrm{avg}$ distribution of four-neighbor molecules crosses that of all other molecules, 104.3--106$^\circ$), and if its $\zeta$ exceeds the value at the saddle point of $P(\zeta,\theta_\mathrm{avg})$ built, for each system and temperature, from the molecules 12--22\,\AA\ from the slab center, a window that includes the subsurface region, where both peaks are well populated (Tables~S14 and S16 in the supplementary material). At and above 345\K\ next to the alkanes, the $s$-state maximum of this distribution is no longer resolved (Table~S16 in the supplementary material). The saddle located by the same procedure nevertheless lies at $\zeta=0.43$--0.57\,\AA\ for octane between 350 and 440\K, close to its values at lower temperatures, except at 415\K\ (0.36\,\AA).

	The $\zeta$ condition matters. A criterion on $\theta_\mathrm{avg}$ alone also admits molecules with four neighbors but no clear gap between the first and second shells, which lie on the $\rho$ side of the saddle, and it roughly doubles the bulk $s$-state fraction. We use this basin criterion throughout, for the chain-length comparison at 295\K\ and for the temperature scans. We call these two conditions on $\theta_\mathrm{avg}$ and $\zeta$ the gate of the basin criterion. Because the gate is determined separately for each system and temperature, its statistical scatter enters the fractions. At 295\K, the saddle of seven independent systems lies between 0.485 and 0.515\,\AA, and their bulk $s$-state fractions, 0.155--0.165, follow it (Sec.~\ref{sec:structure}). From the $s$- and $\rho$-state density profiles, accumulated from every stored configuration of the production runs and every 50\,ps in the other runs, we report the $s$-state fraction $f_s=\int\rho_s\,\mathrm{d}z/\int\rho\,\mathrm{d}z$ in three regions, namely the bulk ($|z|<10$\,\AA), the subsurface (10\,\AA\ to the 90\% point of the water density) and the interfacial layer (between the 90\% and 10\% points). We located the 90\% and 10\% points by linear interpolation between the bin centers of the density profile and counted the bins cut by these boundaries with the fraction of their width inside the region. We also report the subsurface enrichment, that is, the height of the subsurface $s$-state maximum relative to the bulk $s$-state density. Estimated from the scatter between neighboring temperatures, the statistical noise of $f_s$ is 0.002--0.005 (Secs.~S12 and S13 in the supplementary material). Together with the scatter of the gate, the uncertainty of a single value is about $\pm0.01$.

	We also followed the hydrogen-bond and reorientational dynamics of water in the boxes of the structural analysis, which store a configuration every 1\,ps (Table~\ref{table.sys}). A hydrogen bond was assigned to the region of the midpoint of its O$\cdots$O vector at the time origin, and a molecule to the region of its oxygen, with both faces of the slab folded together. The intermittent hydrogen-bond correlation function $C_\mathrm{HB}(t)=\langle h(0)h(t)\rangle/\langle h\rangle$, where $h=1$ for a pair that is hydrogen-bonded by the Luzar--Chandler criterion and $h=0$ otherwise,\cite{Luzar1996} gives the hydrogen-bond time $\tau_\mathrm{HB}=\int_0^\infty C_\mathrm{HB}(t)\,\mathrm{d}t$. The second-order Legendre correlation of the O--H bond vectors $\mathbf{u}$, $C_2(t)=\langle P_2[\mathbf{u}(0)\cdot\mathbf{u}(t)]\rangle$, gives the reorientation time $\tau_2=\int_0^\infty C_2(t)\,\mathrm{d}t$.\cite{Laage2006} Both integrals use the data up to 2\,ps and a stretched-exponential fit beyond (Sec.~S14 in the supplementary material). With 1\,ps frames, the sub-picosecond librational decay is not resolved. This affects absolute times of about 1\,ps or less, but not the comparison between systems. We analyzed the water/vapor and water/heptane boxes at every temperature between 225 and 345\K\ and the water/octane boxes between 225 and 410\K, and, at 295\K, twelve alkanes from \textit{n}-pentane to \textit{n}-hexadecane.
	
	\subsection{Interfacial tensions and correlations}\label{sec:tensions}
	
	The tensions were obtained from the mechanical route,\cite{Kirkwood1949}
	\begin{equation}
		\gamma=\frac{L_z}{2}\left[\langle P_n\rangle-\langle P_t\rangle\right],
		\label{ST.Eqn3}
	\end{equation}
	where $L_z$ is the box length normal to the interfaces, and $\langle P_n\rangle$ and $\langle P_t\rangle$ are the average normal ($zz$) and tangential ($xx$, $yy$) components of the pressure tensor, respectively. For the pure-liquid boxes, Eq.~\eqref{ST.Eqn3} gives $\gamma_w$ or $\gamma_a$ directly. For the three-phase boxes, it gives $\gamma_{aw}+\gamma_a$, and we obtained $\gamma_{aw}$ by subtracting the pure-alkane surface tension $\gamma_a$ simulated at the same temperature. Each tension refers to liquids that coexist with their own vapor at the simulated temperature, and none to mutually saturated phases. The three-phase sum is the quantity that enters $S$, so that $S$ and $T_w$ do not depend on this subtraction. Only $\gamma_{aw}$ on its own, and through it $\theta_c$, assumes that the alkane/vapor interface of the three-phase box has the tension of the pure alkane. The two differ through the water dissolved in the alkane film and the water vapor in the gap. Since $\gamma_w$ comes from the pure-water box and the water/alkane interface involves both liquids in any case, this is the only difference between the three-phase sum and the sum of the initial tensions. By the Gibbs adsorption equation, the water changes the alkane/vapor tension by $\Delta\gamma_a=-k_\mathrm{B}T\,\Gamma_w$, where $\Gamma_w$ is the relative surface excess of water at the alkane/vapor interface, so that $S$ of the pure liquids is $S+\Delta\gamma_a$. We measured $\Gamma_w$ from the water and alkane density profiles of the production runs (Sec.~S8 in the supplementary material). Near $T_w$ of heptane, $|\Delta\gamma_a|\leq0.002$\mNm. Near $T_w$ of octane, where the water vapor in the gap reaches 0.7--2.3\,bar, six of the seven runs between 395 and 425\K\ give $\Delta\gamma_a$ between $-0.01$ and $-0.03$\mNm\ (weighted mean $-0.024\pm0.004$\mNm), and the run at 420\K\ gives $-0.09$\mNm. This raises $T_w$ of octane, and $\Delta T_w$, by about 1\K, well within their statistical uncertainties, and the value at 420\K\ alone would correspond to 5\K. The direct values of $S$ and $\theta_c$ were formed only at temperatures for which Table~S3 in the supplementary material lists a water/vapor tension.
	
	The water/vapor tensions and the three-phase sums $\gamma_{aw}+\gamma_a$ were correlated with an extension of the equation of the International Association for the Properties of Water and Steam (IAPWS-E),\cite{Hrahsheh2024,Rogers2016}
	\begin{equation}
		\gamma(T)=B\left(\frac{T_c-T}{T_c}\right)^{\mu}\left(1+b\,\frac{T_c-T}{T_c}\right)+\gamma_s\,\mathrm{e}^{-c(T-T_e)}.
		\label{ST.Eqn4}
	\end{equation}
	For water/vapor, $T_c$ is the critical temperature of the model, and $\gamma_s$ is the deviation of the simulated tension from the IAPWS value at $T_e$, following Rogers \textit{et al.}\cite{Rogers2016} For the three-phase sums, by contrast, Eq.~\eqref{ST.Eqn4} serves only as a flexible correlating function, and $T_c$, $\gamma_s$ and $T_e$ have no direct physical meaning. A fit of Eq.~\eqref{ST.Eqn4} to these sums with $T_c$ free does not determine $T_c$ for heptane ($652\pm75$\K), whose data end far below any plausible value. We therefore determined $T_c$ in a separate first step from the high-temperature data alone. We fitted the original IAPWS form, that is, Eq.~\eqref{ST.Eqn4} without the exponential term, to the sums at $T\geq285$\K\ with $B$, $b$ and $T_c$ free. This gives $T_c=620\pm19$\K\ for heptane and $626.5\pm2.6$\K\ for octane, both between the critical temperatures of water and of the alkane. In the second step, we held $T_c$ fixed at 620.2 and 626.5\K\ and fitted $B$, $b$, $c$ and $T_e$ of Eq.~\eqref{ST.Eqn4} to the whole range. Shifting $T_c$ by two standard errors in either direction changes $T_w$ of heptane by less than 1\K\ and that of octane by up to 3\K. These and the other variants of the procedure that we tested are given in Sec.~S2 in the supplementary material. In all fits, $\mu=1.256$ and $\gamma_s=1.0$\mNm\ were held fixed. All correlations are unweighted least-squares fits. The standard errors at the lowest temperatures are themselves uncertain (see below and Sec.~S3 in the supplementary material), and weighting by them would make the shape of the correlations depend on these uncertain values. Weighted fits give nearly the same wetting temperatures (Sec.~\ref{sec:wetting}).
	
	To avoid compounding fitting errors in $S$, we correlated the quantity measured in the three-phase boxes, $\gamma_{aw}+\gamma_a$, directly with Eq.~\eqref{ST.Eqn4} and obtained $\gamma_{aw}$ afterwards by subtracting the alkane/vapor correlation. The spreading coefficient, $S=\gamma_w-(\gamma_{aw}+\gamma_a)$, then involves only two correlated quantities. We correlated the water/vapor data set over the temperature range of each alkane system, 225--345\K\ for heptane (26 temperatures) and 225--440\K\ for octane (45 temperatures), so that $S$ is formed from correlations spanning the same temperatures. The two water correlations differ by at most 0.11\mNm\ over 225--345\K. Since $S$ of heptane changes by only 0.017\mNm\ per kelvin near $T_w$, even this small difference matters, and a common water correlation raises $T_w$ of heptane by 3\K\ (Sec.~S2 in the supplementary material). The alkane surface tensions were correlated with the form of Miqueu \textit{et al.}\cite{Miqueu2000} as used by Klein \textit{et al.},\cite{Tobias2020}
	\begin{equation}
		\gamma_a(T)=a\,\tau^{1.26}\left(1+b\,\tau^{1/2}+c\,\tau\right),\qquad \tau=1-\frac{T}{T_c},
		\label{ST.Eqn5}
	\end{equation}
	with $T_c$ fixed at the TraPPE-UA critical temperature. All parameters are listed in Table~\ref{table.1}. All values of $S$ and $\theta_c$ for heptane use the 225--345\K\ water correlation, and those for octane the 225--440\K\ correlation.
	
	We calculated $S(T)$ and $\theta_c(T)$ from the correlated tensions with Eqs.~\eqref{eqn1} and \eqref{eqn2}. The standard error of each tension simulated in this work is the standard deviation of exact 5\,ns block averages of the pressure tensor divided by $\sqrt{N_b}$, with $N_b=40$ for the 200\,ns runs and 20 for the 100\,ns runs. These blocks are statistically independent at 240\K\ and above (Sec.~S3 in the supplementary material). At 225 and 230\K, the slow structural relaxation of supercooled water makes the standard error grow with the block length, and the independent replicas of Sec.~\ref{sec:protocol} confirm the block estimates at 225 and 240\K\ within about 0.1\mNm\ (Sec.~S3 in the supplementary material). At 230 and 235\K, where no replicas exist, the block estimates may understate the standard errors by up to about 50\%, but these points carry little weight near either wetting temperature. For the replica sets, the standard error is the standard deviation of the 20 replica means divided by $\sqrt{20}$, and where a run and a replica set exist at the same temperature (225 and 240\K), we used their inverse-variance-weighted mean.
	
	The standard errors were propagated to $S$ assuming independent errors in $\gamma_w$ and $\gamma_{aw}+\gamma_a$, $\sigma_{S,i}=(\sigma_{w,i}^2+\sigma_{aw+a,i}^2)^{1/2}$, which gives $\sigma_S=0.11$--0.62\mNm\ for heptane and 0.11--0.76\mNm\ for octane, largest at the lowest temperatures. Because $\theta_c$ is a nonlinear function of the tensions that vanishes for $S\geq0$, we obtained its uncertainty by Monte Carlo sampling (20\,000 samples) of $\gamma_w$, $\gamma_{aw}+\gamma_a$ and $\gamma_a$ independently within their standard errors. In each sample, $\gamma_{aw}=(\gamma_{aw}+\gamma_a)-\gamma_a$, so that the correlation between $\gamma_{aw}$ and $\gamma_a$ is preserved. We report the 16th and 84th percentiles of the resulting distribution of $\theta_c\geq0$ (Sec.~S1 in the supplementary material, Eqs.~(S1) and (S2)). To measure how well the correlations describe the simulated values of $S$, we use the reduced chi-square,
	\begin{equation}
		\chi^2_\nu=\frac{1}{N-p}\sum_{i=1}^{N}\left[\frac{S_i-S_\mathrm{corr}(T_i)}{\sigma_{S,i}}\right]^2,
		\label{chi2}
	\end{equation}
	where $N$ is the number of simulated temperatures and $p=8$ is the number of adjustable parameters of the two correlations entering $S$ (four each for $\gamma_w$ and $\gamma_{aw}+\gamma_a$). A value close to 1 means that the scatter of the simulated values about the correlation is consistent with their standard errors. For heptane ($N=26$), $\chi^2_\nu=0.8$, and the correlated $S(T)$ lies within $1.4\,\sigma_S$ of the simulated values at every temperature. For octane ($N=42$), $\chi^2_\nu=1.4$, with a largest deviation of $3.0\,\sigma_S$. Since the parameters enter nonlinearly and the two correlations are fitted separately, $N-p$ is only an approximate number of degrees of freedom. Scaling the errors of the three-phase sums by $\sqrt{\chi^2_\nu}$ changes the intervals of $T_w$ by about 1\K\ or less (Sec.~S4 in the supplementary material). The largest deviations of single tensions from their correlations are those of $\gamma_w$ at 375\K\ ($-3.8\,\sigma$) and of the octane three-phase sum at 410\K\ ($-3.4\,\sigma$). Leaving out either point shifts $T_w$ of octane by $-0.7$ or $+1.9$\K, respectively, and leaves that of heptane unchanged.
	
	We obtained the uncertainty in $T_w$ by a parametric bootstrap. Each tension was perturbed by Gaussian noise of its standard error, both correlations entering $S$ were refitted, including the first step for $T_c$, and $T_w$ was recomputed for 1500 replicas, with the same perturbed water data entering both systems in each replica. Because $T_w$ is the root of $S(T)$, its uncertainty is roughly $\sigma_S/(\mathrm{d}S/\mathrm{d}T)$. With $\mathrm{d}S/\mathrm{d}T\approx0.017$\mNm\,K$^{-1}$ for heptane and 0.020\mNm\,K$^{-1}$ for octane at $T_w$, an error of 0.1\mNm\ in $S$ corresponds to about 5--6\K\ in $T_w$.
	
	\begin{table*}[t]
		\centering
		\small
		\caption{Correlation parameters for the simulated tensions: water/vapor tensions and three-phase sums $\gamma_{aw}+\gamma_a$ with Eq.~\eqref{ST.Eqn4} (top) and alkane/vapor surface tensions with Eq.~\eqref{ST.Eqn5} (bottom). Values in italics were held fixed. The wetting temperatures quoted in the text were computed with the unrounded parameters; the rounded values listed here reproduce them within 0.2\K.}
		\label{table.1}
		
			\footnotesize
			\begin{ruledtabular}
\begin{tabular}{llccccccc}
System & Correlation & $T_c$/K & $\mu$ & $B$/mN\,m$^{-1}$ & $b$ & $\gamma_s$/mN\,m$^{-1}$ & $c$/K$^{-1}$ & $T_e$/K \\
				\hline
				Water/vapor, 225--345\,K (heptane analysis)\footnotemark[1] & IAPWS-E & \textit{640.15}\cite{Vega2007} & \textit{1.256} & 234.71 & $-0.6697$ & \textit{1.0} & 0.04070 & 247.68 \\
				Water/vapor, 225--440\,K (octane analysis)\footnotemark[1] & IAPWS-E & \textit{640.15}\cite{Vega2007} & \textit{1.256} & 238.79 & $-0.6998$ & \textit{1.0} & 0.02466 & 278.85 \\
				Water/heptane + heptane/vapor\footnotemark[2] & IAPWS-E & \textit{620.2} & \textit{1.256} & 242.36 & $-0.6993$ & \textit{1.0} & 0.02266 & 285.13 \\
				Water/octane + octane/vapor\footnotemark[2] & IAPWS-E & \textit{626.5} & \textit{1.256} & 244.60 & $-0.6677$ & \textit{1.0} & 0.06148 & 238.31 \\
				\hline
				System & Correlation & $T_c$/K & $a$/mN\,m$^{-1}$ & $b$ & $c$ & & & \\
				\hline
				Heptane/vapor & Eq.~\eqref{ST.Eqn5} & \textit{540.11}\footnotemark[3] & 77.441 & $-0.6443$ & 0.4043 & & & \\
				Octane/vapor & Eq.~\eqref{ST.Eqn5} & \textit{570.20}\footnotemark[4] & 80.360 & $-0.7303$ & 0.4672 & & & \\
\end{tabular}
\end{ruledtabular}
			\footnotetext[1]{The water/vapor data set of Sec.~\ref{sec:protocol} (Table~S3 in the supplementary material; values of Ref.~\onlinecite{Hrahsheh2024} and of this work) correlated over the temperature range of each alkane system; the two correlations differ by at most 0.11\mNm\ over 225--345\,K.}
\footnotetext[2]{Correlation of the combined tension $\gamma_{aw}+\gamma_a$ measured in the three-phase boxes; $\gamma_{aw}$ follows by subtracting the corresponding alkane/vapor correlation. The parameters of the heptane correlation are strongly correlated and poorly determined individually (Tables~S4 and S5 in the supplementary material), whereas the correlated tension is not; for this correlation the exponential term of Eq.~\eqref{ST.Eqn4} is not a small correction, and the parameters have no physical meaning individually.}
\footnotetext[3]{TraPPE-UA value from the supplementary material of Ref.~\onlinecite{Ogunronbi2018}.}
\footnotetext[4]{TraPPE-UA value from Ref.~\onlinecite{Martin1998}.}
		
	\end{table*}
	
	\section{Results and discussion}
	
	\subsection{Interfacial density profiles}\label{sec:profiles}
	
\begin{figure}[tb]
		\centering
		\includegraphics[width=\columnwidth]{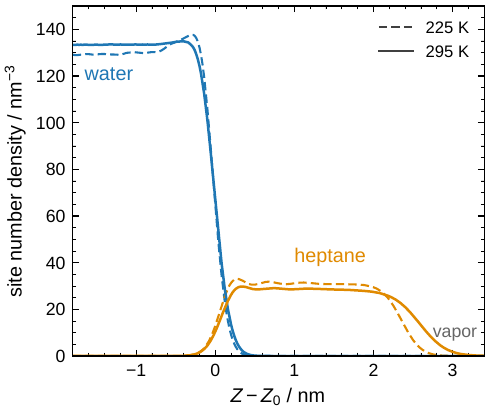}
		\caption{Interaction-site number density profiles of TIP4P/2005 water (O, H, H and M sites) and TraPPE-UA heptane (CH$_3$ and CH$_2$ groups) across the water/heptane interface at 225\K\ (dashed) and 295\K\ (solid), from the runs of the water/heptane box of the structural analysis (Table~\ref{table.sys}), averaged over the two interfaces of the box. The bulk plateaus, ${\approx}133$\,nm$^{-3}$ for water and ${\approx}29$\,nm$^{-3}$ for heptane at 295\K, correspond to molecular densities of 33.4 and 4.1\,nm$^{-3}$, respectively. $Z_0$ is the position at which the water density falls to half its bulk value.}
		\label{fig1:SD}
	\end{figure}

	Fig.~\ref{fig1:SD} compares the water/heptane density profiles at 225\K\ and 295\K. At 225\K, both profiles show a pronounced apophysis, i.e., a dense layer at the interface. Such an apophysis has been observed previously in water and alkane systems, and it indicates enhanced interfacial ordering.\cite{Qiu2017,Neupane2021,Hrahsheh2023,Hrahsheh2024} At 295\K, the profiles are smoother and the apophysis largely disappears. On the alkane side, the low-temperature peak reflects an increased alignment of chains at the interface. The water/octane profiles from the 2\,fs production runs (Fig.~S5 in the supplementary material) show the same features, with an apophysis on both sides of the interface at 225\K\ that disappears at 295\K, and they are similar to those of Neupane and Wilemski.\cite{Neupane2021}
	
	\subsection{Interfacial tensions}\label{sec:tensions_res}
	
\begin{figure}[tb]
		\centering
		\includegraphics[width=\columnwidth]{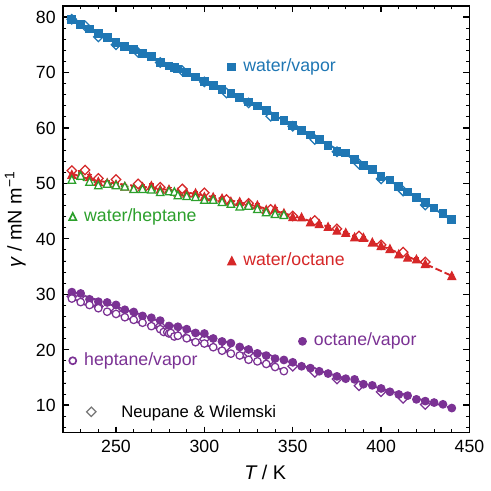}
		\caption{Surface and interfacial tensions of TIP4P/2005 water/vapor (filled squares; values of our earlier work\cite{Hrahsheh2024} and of this work, Table~S3 in the supplementary material), water/octane (filled triangles), water/heptane (open triangles), octane/vapor (filled circles) and heptane/vapor (open circles). Lines are the correlations of Table~\ref{table.1}. IAPWS-E, Eq.~\eqref{ST.Eqn4}, is used for water/vapor (solid; the 225--440\K\ correlation), water/octane (dashed) and water/heptane (dotted), where the last two are obtained by subtracting the alkane/vapor correlation from the correlated three-phase sum. The form of Klein \textit{et al.}, Eq.~\eqref{ST.Eqn5}, is used for octane/vapor and heptane/vapor (dash--dot). Open diamonds are the water/vapor, water/octane and octane/vapor tensions of Neupane and Wilemski\cite{Neupane2021} for TIP4P/2005 water and the PYS model of octane, obtained with truncated Lennard-Jones interactions and tail corrections. Error bars are standard errors (0.07--0.64\mNm, largest below 245\K) and are mostly hidden by the symbols. The water/octane runs at 430 and 435\K\ are not shown because the octane separated from one water face during production (Sec.~S6 in the supplementary material).}
		\label{fig2:ST}
	\end{figure}

\begin{figure}[tb]
		\centering
		\includegraphics[width=\columnwidth]{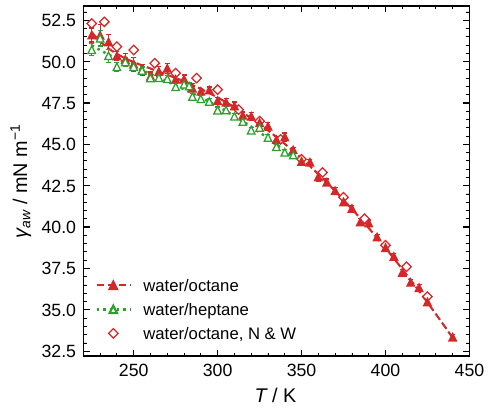}
		\caption{Water/octane (filled triangles, dashed line) and water/heptane (open triangles, dotted line) interfacial tensions. Symbols are the simulated three-phase sums minus the alkane/vapor tension simulated at the same temperature, with standard errors, and lines are the correlations of Table~\ref{table.1}, each obtained as the correlated three-phase sum minus the corresponding alkane/vapor correlation. Open diamonds are the water/octane values of Neupane and Wilemski\cite{Neupane2021} (N \& W in the legend).}
		\label{ST_fit}
	\end{figure}

	Fig.~\ref{fig2:ST} shows the simulated water/vapor, alkane/vapor and water/alkane tensions together with their correlations. All tensions decrease smoothly with temperature over most of the range. The water/vapor tension shows a secondary inflection at low temperature, which the exponential term of Eq.~\eqref{ST.Eqn4} is designed to capture.\cite{Hrahsheh2024,Rogers2016} The curvature of $\gamma_w$ changes sign near 270\K\ (225--345\K\ correlation). At a given temperature, octane has the larger surface tension and the larger interfacial tension with water, by about 1.6 and 0.5\mNm, respectively, at 295\K. The water/heptane and water/octane interfacial tensions are compared directly in Fig.~\ref{ST_fit}, together with the data of Neupane and Wilemski,\cite{Neupane2021} who used a different united-atom model of octane (PYS), a cross interaction adjusted to experiment near 300\K\ and truncated dispersion with tail corrections (Sec.~S5 in the supplementary material). Their individual tensions differ from ours by 0.3--0.7\mNm, but these offsets largely cancel in $S$. Since both cross interactions were adjusted near room temperature, only the temperature dependence of $S$ is an independent comparison, and we compare the two data sets at the level of $S$ and $\theta_c$. Over 225--345\K, our correlated water/octane and water/heptane tensions differ by only 0.3--0.8\mNm, with the water/octane tension always the larger, as in experiment at 295\K.\cite{Goebel1997} A likely reason is that, in the model, octane has a smaller fraction of the more strongly attracting CH$_3$ groups (two in eight, against two in seven), which weakens its adhesion to water relative to its cohesion. We did not test this directly. The water/octane values of Neupane and Wilemski\cite{Neupane2021} lie close to ours over the whole range. Below about 245\K, the standard errors of the water-containing systems grow to 0.2--0.6\mNm, because the structural relaxation of supercooled TIP4P/2005 water becomes progressively slower (Sec.~S3 in the supplementary material), and the scatter of the points about the correlations grows accordingly.
	
	\subsection{Spreading coefficients and wetting temperatures}\label{sec:wetting}

\begin{figure}[tb]
		\centering
		\includegraphics[width=\columnwidth]{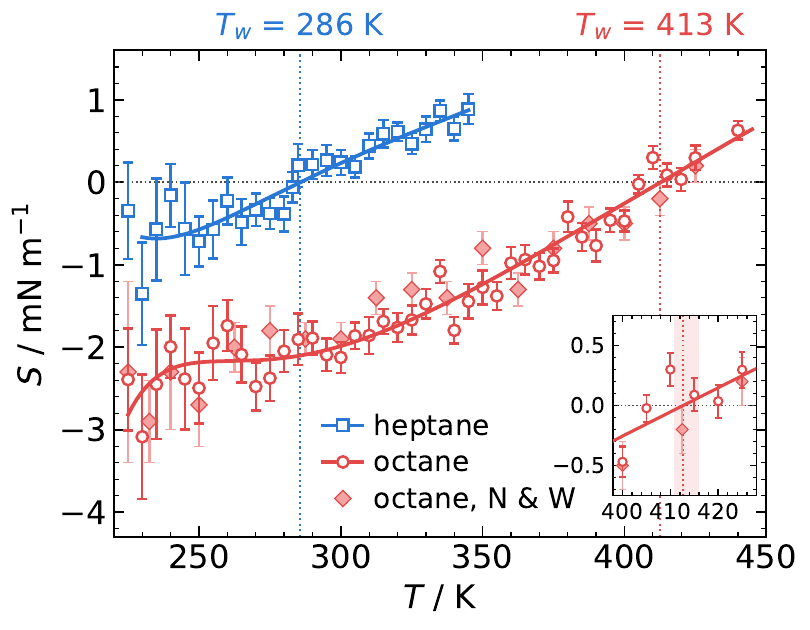}
		\caption{Initial spreading coefficient $S$ of heptane (squares) and octane (circles) on water. Open symbols are calculated directly from the simulated tensions at each temperature, with error bars propagated from the standard errors of the tensions (Sec.~\ref{sec:tensions}), and lines are calculated from the correlations of Table~\ref{table.1}, with $S=\gamma_w-(\gamma_{aw}+\gamma_a)$ evaluated from the correlated water tension and the correlated three-phase sum. The dotted vertical lines mark $T_w$ obtained from the correlations. The inset enlarges the octane data at 400--425\K, where the shaded band is the 68\% bootstrap interval of $T_w$. Diamonds are the values of Neupane and Wilemski\cite{Neupane2021} (N \& W in the legend) for TIP4P/2005 water and the PYS model of octane, obtained with truncated Lennard-Jones interactions and tail corrections. The water/octane runs at 430 and 435\K\ are not shown because the octane separated from one water face during production (Sec.~S6 in the supplementary material).}
		\label{fig3:Sp}
	\end{figure}

\begin{figure}[tb]
		\centering
		\includegraphics[width=\columnwidth]{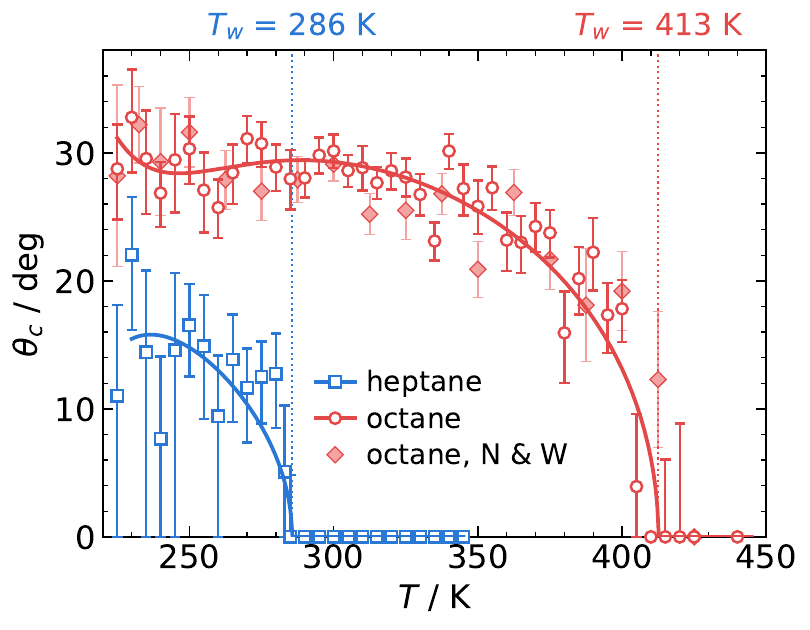}
		\caption{Initial contact angle $\theta_c$ of heptane (squares) and octane (circles) on water, with the same symbols as in Fig.~\ref{fig3:Sp}. The error bars of the open symbols are the 16th and 84th percentiles of a Monte Carlo propagation of the standard errors of the three tensions (Sec.~\ref{sec:tensions}), and $\theta_c=0$ wherever $S\geq0$. Lines are calculated from the correlations of Table~\ref{table.1}, and the dotted vertical lines mark $T_w$.}
		\label{fig4:Sp}
	\end{figure}

	Figs.~\ref{fig3:Sp} and \ref{fig4:Sp} show $S$ and $\theta_c$ for both alkanes on water, and Table~\ref{table.tw} collects the wetting temperatures. For heptane, the correlated $S$ increases monotonically with temperature and changes sign at $T_w=285.6$\K\ ($\TwHept\pm\uTwHept$\K), where $\theta_c$ vanishes. The directly simulated points, which include the replica set at 283\K, change sign between 283 and 285\K, just below the correlated value. Because $S$ changes by only ${\approx}0.017$\mNm\ per kelvin in this range, an offset of 0.1\mNm\ in $S$ moves $T_w$ by about 6\K, and the other estimates of Table~\ref{table.tw} lie between 283.5 and 288.6\K.
	
	At 295\K, heptane is just above the transition ($S\approx+0.15$\mNm\ from the correlation and $+0.27\pm0.19$\mNm\ directly), in agreement with our earlier 5\,fs simulations ($+0.27$ and $+0.34$\mNm; Sec.~S1 in the supplementary material) and below the experimental initial value of 0.57\mNm.\cite{Goebel1997,Hrahsheh2023}
	
	Within \TloHept--\ThiHept\K, the contact angle of heptane increases on cooling from zero at $T_w$ to a shallow maximum of about $16^\circ$ near 235--240\K. The correlated curve then decreases slightly, but the directly simulated points at 225--235\K\ are too uncertain to resolve this. All directly simulated values of $S$ below 285\K\ are negative. Those at 225 and 240\K\ are small ($-0.34\pm0.59$ and $-0.16\pm0.38$\mNm, $\theta_c\approx11^\circ$ and $8^\circ$) and do not differ significantly from zero. They do not indicate an approach to wetting at these temperatures. Both lie within 1.4 standard errors of the correlated $S$, and their large standard errors reflect the slow fluctuations of supercooled water (Sec.~S3 in the supplementary material).
	
	Octane behaves very differently. At 295\K, it wets water only partially, with $S\approx-2.03$\mNm\ from the correlation and $-2.09\pm0.20$\mNm\ directly, and $S$ increases so slowly with temperature that complete wetting is reached only at $T_w=412.6$\K\ ($\TwOct\pm\uTwOct$\K). The independent data of Neupane and Wilemski for PYS octane follow the same $S(T)$ (Fig.~\ref{fig3:Sp}), and their wetting temperature, $423\pm6$\K, lies within 1.6 combined uncertainties of ours. The direct values of $S$ change sign between 405 and 410\K, but they lie within 2.2 standard errors of zero at every temperature between 405 and 425\K, so that the direct crossing is poorly defined (inset of Fig.~\ref{fig3:Sp}). We take the correlation-derived value as our best estimate because it uses all simulated temperatures, and the methods that use the whole high-temperature range give 411--413\K\ (Table~\ref{table.tw}).
	
	The two wetting temperatures differ by 127.0\K. Since both share the water/vapor data, we obtained the uncertainty of this difference from a joint bootstrap, in which the same perturbed water data enter both systems in each replica. It gives 123--134\K\ at 68\% and 118--140\K\ at 95\% (Table~\ref{table.tw}). These intervals are statistical only. The difference also depends on how the zero crossings are located and on the choice of the water correlation, and these alternative treatments give about 120--130\K\ (Table~\ref{table.tw} and Table~S7 in the supplementary material). We therefore report $\Delta T_w=\DTw$\K, with a 68\% statistical interval of 123--134\K\ and a range of about 120--130\K\ from the treatment of the data. In every case, one methylene unit shifts the initial wetting temperature by well over 100\K.

The intervals of Table~\ref{table.tw} are statistical, and Table~S11 in the supplementary material collects them together with the systematic effects discussed here. Systematic effects move the absolute wetting temperatures by more, and we estimated three of them by dividing the change they cause in $S$ by $\mathrm{d}S/\mathrm{d}T\approx0.017$--0.020\mNm\,K$^{-1}$. Slab tensions depend on the slab thickness and the lateral box size.\cite{Orea2005,Werth2013,MacDowell2014} The thinner alkane films of the structural boxes (2.6\,nm instead of 3.4\,nm, in boxes about 4 instead of 3.5\,nm wide) lower the three-phase tensions by 0.24\mNm\ for heptane and by 0.31--0.36\mNm\ for octane (Sec.~S7 in the supplementary material), which would lower $T_w$ by about 14 and 18\K, respectively, but $\Delta T_w$ by only about 4\K. This is the combined effect of film thickness and lateral box size, which we did not separate. The change from a 5 to a 2\,fs time step changes the alkane-side tensions of heptane at 295\K\ by up to 0.17\mNm, or about 10\K\ in $T_w$ (Sec.~S1 in the supplementary material). At 295\K, our initial spreading coefficient of heptane, 0.15--0.27\mNm, lies 0.3--0.4\mNm\ below the experimental value,\cite{Goebel1997} which corresponds to about 18--25\K\ if the offset is the same at all temperatures. Both alkanes share the water model and the cross interaction, and we expect these shifts to have the same sign for both and to cancel largely in $\Delta T_w$, as the effect of the film thickness does, but only the film thickness was tested for both alkanes. The films are not identical at the two wetting temperatures, however. Because the liquid expands on heating, the octane films are on average about 4.0\,nm thick near 413\K, against 3.4\,nm for heptane at 286\K, and their broad time-averaged density profile shows that the films on the two water faces fluctuate in thickness there (Sec.~S8 in the supplementary material). The effect of the film thickness should be smaller between 3.4 and 4.0\,nm than between 2.6 and 3.4\,nm, but we have tested neither this nor the effect of these fluctuations.

	\begin{table}[tb]
		\centering
		\footnotesize
		\caption{Initial wetting temperatures of heptane ($T_w^{\mathrm{C}_7}$) and octane ($T_w^{\mathrm{C}_8}$) on TIP4P/2005 water and their difference. The first row is our best estimate; the full list of alternative treatments is given in Table~S7 in the supplementary material.}
		\label{table.tw}

		\begin{ruledtabular}
\begin{tabular}{lccc}
Estimate & $T_w^{\mathrm{C}_7}$/K & $T_w^{\mathrm{C}_8}$/K & $\Delta T_w$/K \\
			\hline
			Correlations & 285.6 & 412.6 & 127.0 \\
			Joint bootstrap, median & 285.2 & 413.1 & 128.0 \\
			\quad 68\% interval & 281--289 & 411--416 & 123--134 \\
			\quad 95\% interval & 276--293 & 408--420 & 118--140 \\
			Weighted fits & 285.5 & 411.6 & 126.2 \\
			Common water correlation & 288.6 & 412.6 & 124.0 \\
			Direct zero crossings & 283.5 & 405.3 & 121.9 \\
			Linear fits of direct $S$ & 287.1 & 411.4--412.1 & 124.4--125.1 \\
			Linear fit, incl.\ Ref.~\onlinecite{Neupane2021} & -- & 412.7 & -- \\
			Ref.~\onlinecite{Neupane2021} (PYS octane) & -- & $423\pm6$ & -- \\
\end{tabular}
\end{ruledtabular}
		
	\end{table}
	
	Since the alkane vapor adsorbs on water and lowers $\gamma_w$,\cite{Hauxwell1970,Jho1978} the final spreading coefficient of the mutually saturated system is smaller than the initial one, and the equilibrium wetting temperature of each alkane lies above the initial value reported here. The size of this difference is set by the film pressure of the adsorbed alkane at $T_w$, which we did not calculate. Because $S$ changes so slowly with temperature, a film pressure of only 0.5\mNm\ would raise $T_w$ by 25--30\K. The values of $T_w$ reported here therefore characterize the initial wetting of the pure liquids in this model, and they should not be compared directly with an equilibrium wetting temperature.
	
	\subsection{Low-temperature plateau of the octane contact angle}\label{sec:plateau}
	
	On cooling below about 300\K, the contact angle of octane stops increasing. Between 300 and 225\K, our values (16 points) scatter about a weighted mean of $29.2^\circ$ (standard deviation $1.8^\circ$) with a weighted slope of $+0.014\pm0.026^\circ$\,K$^{-1}$, and those of Neupane and Wilemski\cite{Neupane2021} for PYS octane (8 points) scatter about $28.9^\circ$ ($1.9^\circ$) with a slope of $-0.028\pm0.035^\circ$\,K$^{-1}$. Together (24 points), they scatter about $29.1^\circ$ ($1.8^\circ$) with no resolved temperature dependence (weighted slope $-0.001\pm0.021^\circ$\,K$^{-1}$), and no maximum is resolved in either data set (Fig.~\ref{fig4:Sp}). Heptane behaves differently. According to the correlation, its contact angle continues to increase on cooling down to about 240\K\ (Fig.~\ref{fig4:Sp}), although the directly simulated values below 285\K\ are too uncertain to resolve this increase on their own.
	
	The contrast is clearest in $S$ itself, and Table~\ref{table.2} traces it to the individual tensions. Between 285 and 345\K, $S$ of both alkanes increases with temperature at the same rate, 0.012\mNm\,K$^{-1}$. Below 285\K, $S$ of heptane keeps nearly this rate, whereas that of octane falls to $0.004\pm0.006$\mNm\,K$^{-1}$, so that $S$ of octane remains between about $-2.8$ and $-2.1$\mNm\ and $\theta_c$ levels off. The less precise data of Neupane and Wilemski (6 points below 285\K) give $0.023\pm0.011$\mNm\,K$^{-1}$ for octane, which agrees with our value within 1.4 combined standard errors, and the combined data give $0.009\pm0.005$\mNm\,K$^{-1}$.
	
	\begin{table}[tb]
		\centering
		\small
		\caption{Temperature slopes of the tensions and of $S$ (mN\,m$^{-1}$\,K$^{-1}$) from weighted linear fits to the values of Tables~S1--S3 in the supplementary material in two temperature intervals. The standard error of the last digit is given in parentheses.}
		\label{table.2}
		\begin{ruledtabular}
\begin{tabular}{llcc}
Quantity & Alkane & 225--285\,K & 285--345\,K \\
			\hline
			$\gamma_w$ & & $-0.145(4)$ & $-0.155(2)$ \\
			$\gamma_{aw}+\gamma_a$ & heptane & $-0.156(3)$ & $-0.168(2)$ \\
			 & octane & $-0.150(4)$ & $-0.167(2)$ \\
			$\gamma_a$ & heptane & $-0.113(2)$ & $-0.104(2)$ \\
			 & octane & $-0.106(2)$ & $-0.102(2)$ \\
			$\gamma_{aw}$ & heptane & $-0.042(4)$ & $-0.062(3)$ \\
			 & octane & $-0.045(5)$ & $-0.064(3)$ \\
			$S$ & heptane & $+0.011(5)$ & $+0.012(3)$ \\
			 & octane & $+0.004(6)$ & $+0.012(3)$ \\
\end{tabular}
\end{ruledtabular}
	\end{table}
	
	Since $S=\gamma_w-(\gamma_{aw}+\gamma_a)$, its slope is the difference between the slope of $\gamma_w$ and that of the three-phase tension. Below 285\K, the three-phase tension of octane increases on cooling at nearly the same rate as $\gamma_w$, while that of heptane increases faster. This difference between the two alkanes comes from the alkane surface tensions. That of heptane steepens on cooling more than that of octane, whereas the two interfacial tensions have the same slopes within their standard errors in both intervals. A difference of less than 0.01\mNm\,K$^{-1}$ in the slope of $S$ is thus enough to turn an increasing contact angle into a plateau. Taken alone, the difference between the two slopes of $S$ below 285\K, $0.006\pm0.008$\mNm\,K$^{-1}$, is not resolved, and its size depends on where the two intervals are divided. The plateau of octane is resolved by the 24 contact angles of two independent models, whereas the contrast with heptane rests on the correlations, which use all temperatures. Above 345\K, $S$ of octane becomes steeper, reaching 0.020\mNm\,K$^{-1}$ at $T_w$, as all tensions fall faster on the approach to the alkane critical point.
	
	This balance of slopes accounts for the shape of $\theta_c(T)$ at low temperature. On SPC/E water, Neupane and Wilemski found that the contact angle of octane decreases on cooling,\cite{Neupane2021} which would correspond to a water tension that rises on cooling faster than the alkane-side tension. We did not simulate SPC/E water and cannot test this. The size of the gap in $T_w$ is a separate question, which we address next.
	
	\subsection{Structure of interfacial water}\label{sec:structure}
	
	Such a large shift (${\approx}\DTw$\K) for one methylene unit suggests a structural explanation, for instance, a chain-length-dependent ordering of the hydrogen-bond network of interfacial water. To test this possibility, we classified the water molecules into the tetrahedral, ice-like $s$ state and the disordered, denser $\rho$ state with the basin criterion of Sec.~\ref{sec:twostate} (lowercase $s$ distinguishes the structural state from the spreading coefficient $S$). Since only water molecules enter this classification, the alkane affects it solely through its influence on water. We made two comparisons, one across chain length at 295\K, for \textit{n}-hexane to \textit{n}-tetradecane, and one across temperature, for heptane and octane. Table~\ref{table.3} summarizes both.
	
	\begin{table}[tb]
		\centering
		\small
		\caption{Two-state measures of interfacial water. Columns 2 and 3: water/vapor and the six water/alkane systems (\textit{n}-hexane to \textit{n}-tetradecane; mean $\pm$ standard deviation) at 295\K. Column 4: octane-minus-heptane difference in the production runs, averaged over the 25 common temperatures between 225 and 345\K\ (mean $\pm$ standard error). The numbers in parentheses are the uncertainties in the last digit. $f_s$ is the $s$-state fraction in the three regions defined in Sec.~\ref{sec:twostate}, and the enrichment is the subsurface maximum of the $s$-state density relative to its bulk value. The statistical uncertainty of a single $f_s$ is about 0.01.}
		\label{table.3}
		\begin{ruledtabular}
\begin{tabular}{lccc}
Quantity & Vapor & Alkanes & C$_8-$C$_7$ \\
			\hline
			$f_s$, bulk & 0.160 & 0.160(4) & 0.000(1) \\
			$f_s$, subsurface & 0.172 & 0.164(5) & 0.000(1) \\
			$f_s$, interfacial & 0.115 & 0.124(3) & $-0.001(1)$ \\
			Enrichment & 1.19 & 1.114(6) & 0.000(3) \\
			Width/\AA & 3.30 & 3.62(7) & \\
\end{tabular}
\end{ruledtabular}
	\end{table}
	
\begin{figure}[tb]
		\centering
		\includegraphics[width=\columnwidth]{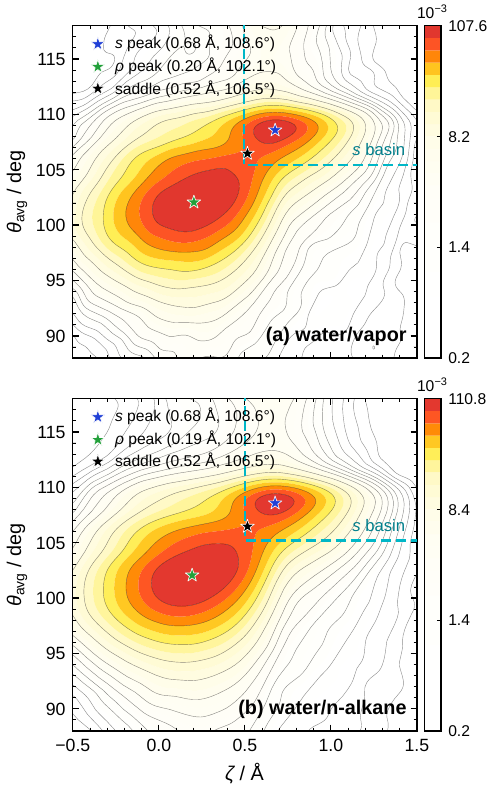}
		\caption{Bivariate distributions $P(\zeta,\theta_\mathrm{avg})$ of all TIP4P/2005 water molecules of the slab at 295\K\ in (a) the water/vapor system and (b) the water/alkane systems. $\zeta$ and $\theta_\mathrm{avg}$ are the descriptors defined in Sec.~\ref{sec:twostate}.\cite{Russo2014,Muthachikavil2022,Yuan2026} Blue, green and black stars mark the $s$-state peak, the $\rho$-state peak and the saddle point, respectively. The cyan dashed lines are the gate of the basin criterion, $\theta_\mathrm{avg}\geq\theta_\mathrm{cut}$ and $\zeta\geq\zeta_\mathrm{saddle}$, where $\zeta_\mathrm{saddle}$ is taken from the distribution of the molecules 12--22\,\AA\ from the slab center ($105.4^\circ$ and 0.495\,\AA\ for water/vapor, $105.2^\circ$ and 0.50\,\AA\ on average for the alkanes), so that the black star, the saddle of the whole-slab distribution shown, lies about 0.02\,\AA\ to the right of the gate. Molecules inside the gate that have exactly four neighbors are counted as $s$ state. Since the distributions for \textit{n}-hexane to \textit{n}-tetradecane are indistinguishable, (b) shows their mean.}
		\label{fig:bivariate}
	\end{figure}

\begin{figure}[tb]
		\centering
		\includegraphics[width=\columnwidth]{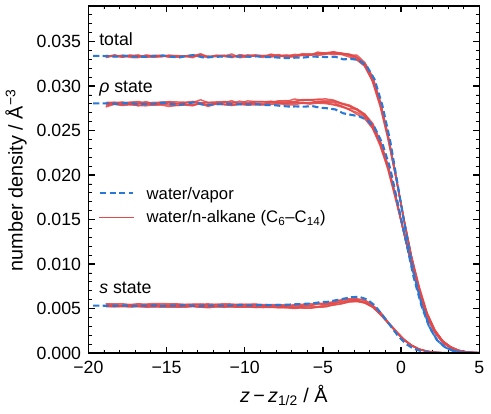}
		\caption{Number density profiles of all water molecules (total), $\rho$-state water and $s$-state water at 295\K, as a function of the distance from the point $z_{1/2}$ at which the total water density falls to half its bulk value (19.95\,\AA\ from the slab center for water/vapor and 19.07--19.09\,\AA\ for the alkane systems). Dashed blue lines correspond to water/vapor, and solid red lines correspond to water/\textit{n}-alkane (\textit{n}-hexane, \textit{n}-heptane, \textit{n}-octane, \textit{n}-decane, \textit{n}-dodecane and \textit{n}-tetradecane). The $s$-state profiles of the six alkane systems differ from their mean by a nearly uniform factor of at most 3\%, which follows the position of the saddle of each system and not the chain length (see text). The statistical noise per 0.5\,\AA\ bin is about $1\times10^{-4}$\,\AA$^{-3}$ for the total and $\rho$-state densities and $3.8\times10^{-5}$\,\AA$^{-3}$ for the $s$-state density.}
		\label{fig:Srho_profiles}
	\end{figure}

	At 295\K, the whole-slab distributions $P(\zeta,\theta_\mathrm{avg})$ (Fig.~\ref{fig:bivariate}) are practically identical with vapor and with any alkane. Because these distributions are dominated by bulk water, we resolved the interfacial region with $z$-dependent profiles (Fig.~\ref{fig:Srho_profiles}), which we compare at equal distance from the point $z_{1/2}$ at which the total water density falls to half its bulk value.
	
	Replacing vapor by an alkane changes the interfacial water measurably (Table~\ref{table.3}). The subsurface enrichment of $s$-state water falls from 1.19 to 1.11, the outermost layer becomes slightly more tetrahedral, and the interface broadens, from a 10--90\% width of 3.3\,\AA\ to 3.5--3.7\,\AA. The bulk $s$-state fraction does not change.
	
	Chain length, by contrast, has no resolved effect. Among the six alkanes, the subsurface enrichment is $1.114\pm0.006$, and this scatter equals the statistical noise of the quantity. The difference from vapor is 12 times larger. The bulk fraction varies between 0.155 and 0.165, but this variation is not monotonic in chain length, and it follows the position of the saddle that defines the classification gate (correlation coefficient $-0.99$). With one common gate for all seven systems ($\zeta\geq0.50$\,\AA, $\theta_\mathrm{avg}\geq105.2^\circ$, the mean of the six alkane gates), the fraction of the molecules 12--22\,\AA\ from the slab center that lie inside the gate, a window that includes the subsurface region, spreads less than half as much among the alkanes (0.008 instead of 0.019). It agrees within 0.001 for heptane and octane and is higher next to vapor than next to the alkanes by 0.012 instead of 0.008 (Sec.~S11 in the supplementary material). The absence of a chain-length effect is therefore not produced by the system-specific gates. When each $s$-state profile is divided by its bulk value, the six profiles coincide within the noise (Sec.~S11 in the supplementary material). The only trend with chain length is a slight narrowing of the interface, from 3.72\,\AA\ for \textit{n}-hexane to 3.53\,\AA\ for \textit{n}-tetradecane, which was found earlier.\cite{Hrahsheh2023}
	
\begin{figure}[t]
		\centering
		\includegraphics[width=\columnwidth]{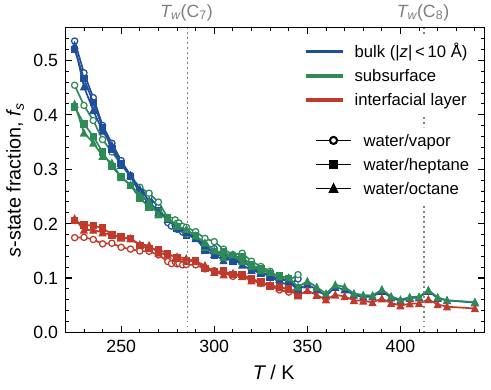}
		\caption{Two-state populations of TIP4P/2005 water in contact with vapor (open circles) between 225 and 345\K, and with heptane (squares, 225--345\K) and octane (triangles, 225--440\K) in the production runs of the wetting analysis: $s$-state fraction $f_s$ in the bulk ($|z|<10$\,\AA), the subsurface region and the interfacial layer between the 90\% and 10\% points of the water density. The dotted lines mark the wetting temperatures of heptane and octane. The uncertainty of a single $f_s$ is about $\pm0.01$.}
		\label{fig:sfracT}
	\end{figure}

\begin{figure}[t]
		\centering
		\includegraphics[width=\columnwidth]{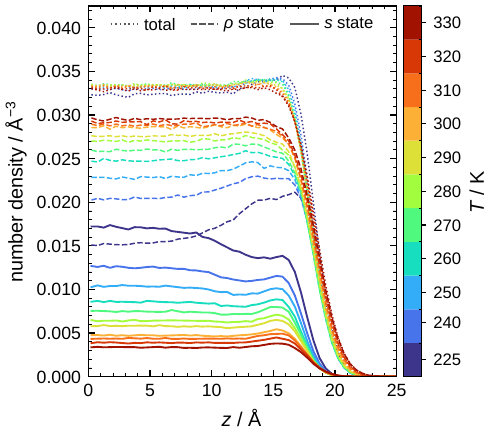}
		\caption{Number density profiles of all water molecules (dotted), $\rho$-state water (dashed) and $s$-state water (solid) in the production runs of water/heptane between 225 and 330\K, as a function of the distance $z$ from the center of the water slab. On heating, the bulk $s$-state density falls about fivefold, and a subsurface $s$-state maximum near $z\approx15$\,\AA\ appears above about 255\K.}
		\label{fig:heptprofT}
	\end{figure}

	A single temperature cannot exclude a structural change that develops only near the transition. We therefore followed the $s$-state populations of water in the production runs of the wetting analysis, from 225 to 345\K\ for heptane and from 225 to 440\K\ for octane, through both wetting temperatures, and compared them with water/vapor between 225 and 345\K\ (Figs.~\ref{fig:sfracT} and \ref{fig:heptprofT}). In all three systems, the bulk $s$-state fraction decreases from 0.52--0.54 at 225\K\ to 0.08--0.10 at 345\K. Next to octane it levels off at 0.055--0.064 between 395 and 440\K. The only outlier, 0.076 at 415\K, follows an unusually low saddle of the gate, as described above for 295\K. Octane and heptane agree at every common temperature. Their mean differences are 0.001 or less (Table~\ref{table.3}), and no single difference exceeds 0.02 (Sec.~S12 in the supplementary material). The boxes of the structural analysis give the same fractions, on average within 0.004 (Secs.~S12 and S13 in the supplementary material).
	
	Compared with vapor, an alkane changes the temperature dependence in two small, smooth ways (Fig.~\ref{fig:sfracT}). Below about 260\K, the interfacial layer is more tetrahedral next to the alkane than next to vapor, by 0.02--0.03 ($f_s=0.21$ compared with 0.17 at 225\K). Next to vapor, the interfacial fraction rises smoothly on cooling, from 0.15 at 260\K\ to 0.17 at 225\K, consistent with the rise of the $s$-state fraction near the water/vapor interface that Yuan \textit{et al.} found for the same model.\cite{Yuan2026} The subsurface enrichment that develops on heating is weaker next to the alkane and sets in about 10\K\ later (Tables~S14 and S15 in the supplementary material). The profiles for water/heptane (Fig.~\ref{fig:heptprofT}) show this development. At 225\K, the $s$-state density decreases steadily from the slab center toward the interface, and above about 255\K\ a subsurface maximum appears near $z\approx15$\,\AA.
	
	The bivariate distributions evolve continuously and in the same way in all three systems (Secs.~S12 and S13 in the supplementary material). The ratio of the $s$-state to the $\rho$-state peak height passes through unity at 289\K\ next to vapor and at 285\K\ next to both heptane and octane. This crossover is therefore a property of TIP4P/2005 water itself. Its proximity to $T_w$ of heptane is coincidental, since the same crossover occurs next to octane, whose $T_w$ lies ${\approx}\DTw$\K\ higher.
	
	None of these quantities shows any feature at the wetting temperature of heptane, ${\approx}\TwHept$\K, or of octane, ${\approx}\TwOct$\K, or anywhere between 225 and 440\K, beyond the smooth trends of Fig.~\ref{fig:sfracT}. Above 345\K, where the $s$-state maximum is no longer resolved, the gate rests on a saddle located on a shoulder, and the test is correspondingly weaker near $T_w$ of octane. This is a consistency check rather than a decisive test, since $S=0$ is a condition on three independently defined tensions that a planar water/alkane interface has no reason to register locally. The water-side structure nevertheless changes continuously through both wetting transitions. Together with its insensitivity to chain length (mean differences of 0.001 or less in $f_s$ between heptane and octane, against 0.01 between vapor and an alkane at 295\K\ and up to 0.03 at 225\K), this argues against a change in the balance of tetrahedral and disordered interfacial water as the origin of the shift in $T_w$.

\begin{figure*}[tb]
		\centering
		\includegraphics[width=\textwidth]{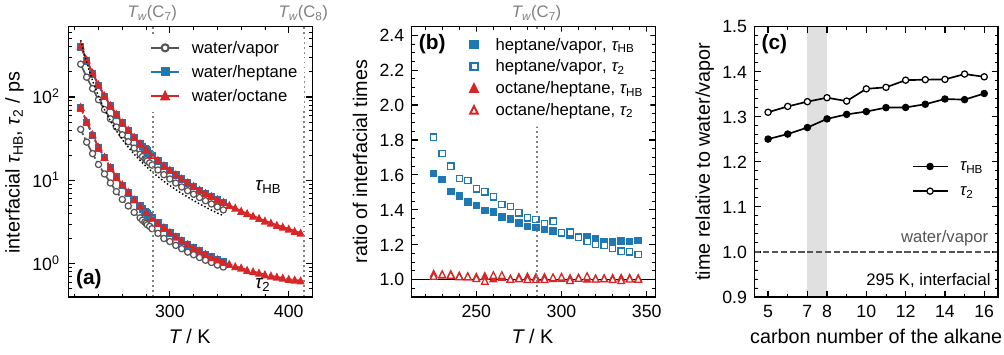}
		\caption{Hydrogen-bond and reorientational dynamics of interfacial water in the boxes of the structural analysis (1\,ps frames). (a) Hydrogen-bond time $\tau_\mathrm{HB}$ (solid lines) and O--H reorientation time $\tau_2$ (dashed lines) in the interfacial layer next to vapor (open circles), heptane (squares) and octane (triangles); the dotted line is $\tau_\mathrm{HB}$ in the bulk region of water/vapor. (b) Ratios of the interfacial times, heptane to vapor (squares) and octane to heptane (triangles), for $\tau_\mathrm{HB}$ (filled) and $\tau_2$ (open), at the 25 common temperatures. (c) Interfacial times at 295\K\ for \textit{n}-pentane to \textit{n}-hexadecane relative to water/vapor; the shaded band marks heptane and octane. The vertical dotted lines mark the wetting temperatures. Values are listed in Tables~S18 and S19 in the supplementary material.}
		\label{fig:hbdyn}
	\end{figure*}

	The hydrogen-bond and reorientational dynamics of interfacial water lead to the same conclusion (Fig.~\ref{fig:hbdyn}). In the bulk region, $\tau_\mathrm{HB}$ agrees within 5\% among water/vapor, water/heptane and water/octane at 240\K\ and above, and within 0.4\% among the twelve alkanes at 295\K. In the interfacial layer, hydrogen bonds persist longer and the O--H bonds reorient more slowly next to heptane than next to vapor. $\tau_\mathrm{HB}$ is 1.22 times the water/vapor value at 345\K\ and 1.61 times at 225\K, and $\tau_2$ is 1.15 and 1.82 times. Interfacial molecules also have more hydrogen bonds next to an alkane, 3.19 against 3.01 per molecule at 295\K. Octane and heptane, in contrast, give nearly the same interfacial dynamics at all 25 common temperatures between 225 and 345\K. The octane-to-heptane ratio has a mean of 1.014 (standard deviation 0.008) for $\tau_\mathrm{HB}$ and 1.010 (0.010) for $\tau_2$, and no single ratio differs from unity by more than 3.4\%. At 295\K, the interfacial $\tau_\mathrm{HB}$ increases from 14.6\,ps for \textit{n}-pentane to 15.8\,ps for \textit{n}-hexadecane, by $0.66\pm0.05$\% per methylene unit, and $\tau_2$ by $0.57\pm0.05$\% per unit, with no step between heptane and octane. Going from heptane to octane lengthens $\tau_\mathrm{HB}$ by 1.5\% and $\tau_2$ by 0.7\%, whereas replacing vapor by heptane lengthens them by 28 and 33\% (Sec.~S14 in the supplementary material).

	Both times also vary smoothly through the wetting temperature of heptane. A cubic polynomial in $1/T$ fits $\ln\tau_\mathrm{HB}$ and $\ln\tau_2$ of the interfacial layer next to heptane within 1\% between 270 and 300\K. The water/octane boxes end at 410\K, 3\K\ below $T_w$ of octane, and the corresponding residuals between 380 and 410\K\ stay within 1\% for $\tau_\mathrm{HB}$ and 1.5\% for $\tau_2$. Within the 1\,ps resolution of these trajectories, neither the populations nor the dynamics of interfacial water single out the wetting temperatures or the step from heptane to octane. The results point instead to the alkane-side tensions, which we examine next.

	\subsection{Thermodynamic origin of the shift in \texorpdfstring{$T_w$}{Tw}}\label{sec:origin}
	
	The origin of the shift becomes clearer from Eq.~\eqref{eqn1} itself. Because $\gamma_w$ is common to both systems, any difference in $S$ comes from $\gamma_a$ and $\gamma_{aw}$. At 295\K, the correlated spreading coefficients are $S\approx+0.15$\mNm\ for heptane and $-2.03$\mNm\ for octane. Of this ${\approx}2.2$\mNm\ difference, 1.60\mNm\ comes from the larger surface tension of octane, 0.53\mNm\ from its larger interfacial tension with water and 0.06\mNm\ from the difference between the two water correlations of Table~\ref{table.1}. The directly simulated tensions give 1.66 and 0.70\mNm\ (Tables~S1 and S2 in the supplementary material). In both cases, the alkane surface tension accounts for about 70\% of the difference. The model reproduces this chain-length increment well. Experimentally, the surface tensions of octane and heptane differ by 1.5\mNm\ at 295\K,\cite{Jasper1972} against 1.6--1.7\mNm\ here, and their temperature slopes, $-0.095$ and $-0.098$\mNm\,K$^{-1}$, respectively, are close to ours (Table~\ref{table.2}), although the TraPPE-UA tensions themselves are about 1.5\mNm\ too high.
	
	This deficit of 2\mNm\ is small, but $S(T)$ for octane increases only slowly, with a mean slope of $\mathrm{d}S/\mathrm{d}T\approx0.0173$\mNm\,K$^{-1}$ between 295\K\ and $T_w$. Closing the deficit therefore requires ${\approx}2.03/0.0173\approx117$\K. Adding the ${\approx}9$\K\ by which $T_w$ of heptane lies below 295\K\ recovers the full shift of ${\approx}\DTw$\K. This estimate restates the correlations rather than predicting them independently, but it shows the mechanism. The small slope of $S(T)$ near the transition amplifies a small chain-length-dependent change in the alkane-side tensions into a large shift of $T_w$, with no need for a change in the structure of interfacial water. For the same reason, small errors in the tensions move $T_w$ a long way: an error of 0.1\mNm\ in $S$ shifts it by 5--6\K\ (Sec.~\ref{sec:tensions}). The absolute wetting temperatures also depend on the water--alkane cross interaction, which is fixed here by one parameter $r$ common to both alkanes. The difference between them arises from the alkane-side tensions and is much less sensitive to it.
	
	This picture refines the chain-length effect on interfacial structure reported earlier.\cite{Hrahsheh2023} At 295\K, going from heptane to octane changes the interfacial structure abruptly on the alkane side, where the interfacial liquid becomes layered and the chains lie more parallel to the interface, whereas the water side changes only slightly in width and orientation (Fig.~\ref{fig:Srho_profiles}). The two-state analysis adds that these water-side changes leave the population of tetrahedral $s$-state water unchanged within its resolution, and the dynamics show that they change the hydrogen-bond and reorientation times of interfacial water by only about 1\%. The chain-length effect is therefore not an ice-like structuring of interfacial water, and its impact on wetting is carried mainly by the alkane surface tension, as the earlier decomposition of $\gamma_{aw}+\gamma_a$ also showed.\cite{Hrahsheh2023}
	
	\section{Conclusions}\label{sec:concl}
	
	In this work, we have used molecular dynamics simulations of \textit{n}-heptane and \textit{n}-octane on TIP4P/2005 water to determine how sensitive the wetting temperature of an oil on water is to its interfacial tensions. Near the transition, the initial spreading coefficient changes by only 0.017--0.020\mNm\ per kelvin. Therefore, $T_w$ moves by about 50--60\K\ for every 1\mNm\ change in the tensions, and an error of 0.1\mNm\ in $S$ shifts it by 5--6\K. One methylene unit illustrates this amplification. At 295\K, the spreading coefficients of heptane and octane differ by ${\approx}2.2$\mNm, and about 70\% of this difference comes from the larger surface tension of octane. This small difference shifts the initial wetting temperature by about \DTw\K, from ${\approx}\TwHept$\K\ for heptane, which is close to room temperature, to ${\approx}\TwOct$\K\ for octane. The 68\% statistical interval of the shift is 123--134\K, and every treatment of the data gives well over 100\K. In addition, the contact angle of octane levels off at ${\approx}29^\circ$ on cooling below about 300\K, because its spreading coefficient becomes nearly independent of temperature, whereas that of heptane continues to increase down to about 240\K.
	
	Interfacial water, by contrast, does not decide the transition. Its structure and dynamics respond clearly to the presence of an alkane. In particular, the balance between tetrahedral and disordered water changes when vapor is replaced by an alkane, and the hydrogen-bond and O--H reorientation times of interfacial water are 15--82\% longer next to heptane than next to vapor between 225 and 345\K. However, interfacial water hardly distinguishes between alkanes. The two-state populations show no resolved dependence on chain length for \textit{n}-hexane to \textit{n}-tetradecane at 295\K, or between heptane and octane at any temperature between 225 and 345\K, and the hydrogen-bond and reorientation times change by less than 1\% per methylene unit from \textit{n}-pentane to \textit{n}-hexadecane. Moreover, neither the populations nor the dynamics single out either wetting temperature. Within the model, this argues that the wetting transition of an alkane on water is set by the alkane-side tensions, mainly the alkane surface tension, rather than by a change in the hydrogen-bond structure of interfacial water.
	
	The same sensitivity makes predictions demanding. To predict an absolute wetting temperature within about 10\K, the tensions must be accurate to about 0.2\mNm, whereas the TraPPE-UA surface tensions of the alkanes, for example, are about 1.5\mNm\ too high. In this work, the absolute values of $T_w$ also depend on the water--alkane cross interaction, which was calibrated only at 295\K. By contrast, differences between related oils are much less sensitive to such errors. Indeed, the thinner alkane films lower $T_w$ by 14--18\K\ but $\Delta T_w$ by only about 4\K, and we expect the other systematic effects to cancel largely in the same way. Moreover, because the alkane vapor adsorbs on water, the equilibrium wetting temperatures of the mutually saturated systems lie above the initial values reported here, possibly by tens of kelvin. An experimental test would need either the tensions of the pure liquids, measured separately, or the film pressure of the adsorbed alkane at $T_w$. With its initial $T_w$ near room temperature, water/heptane is the more accessible of the two systems.

\section*{Supplementary Material}
See the supplementary material for the simulated tensions, spreading coefficients and contact angles; the correlation parameters and residuals; the block-length dependence of the standard errors and the replica runs; the uncertainty of the wetting temperatures; the comparison with the data of Neupane and Wilemski; the octane coverage of the water faces; the thin-film boxes; the water in the alkane films and in the vapor gap; a summary of the uncertainties of the wetting temperatures; the water/octane density profiles; the chain-length, production-run and temperature-resolved two-state analyses; and the hydrogen-bond and reorientational dynamics.

\begin{acknowledgments}
We thank Thomas Vojta for assistance with the Pegasus IV cluster. Computational work was also performed on the Mill HPC cluster at Missouri University of Science and Technology,\cite{Mill} supported by the National Science Foundation under Grant No.\ OAC-1919789.
\end{acknowledgments}

\section*{Author Declarations}
\subsection*{Conflict of Interest}
The authors have no conflicts to disclose.

\subsection*{Author Contributions}
\textbf{Fawaz Hrahsheh:} Conceptualization (lead); Formal analysis (equal); Investigation (lead); Methodology (lead); Supervision (equal); Visualization (lead); Writing -- original draft (lead); Writing -- review \& editing (equal).
\textbf{Moaz M. Altarawneh:} Formal analysis (equal); Writing -- review \& editing (equal).
\textbf{Gerald Wilemski:} Supervision (equal); Writing -- review \& editing (equal).

\section*{Data Availability}
The data that support the findings of this study are available within the article and its supplementary material.

\bibliography{refs,refs_new}

\end{document}